\documentclass[11pt,a4paper]{article}
\usepackage[margin=1.06in]{geometry}
\usepackage{amsmath,amssymb,amsthm,mathtools,booktabs,microtype}
\usepackage[hidelinks]{hyperref}
\newtheorem{theorem}{Theorem}
\newtheorem{lemma}[theorem]{Lemma}

\newcommand{\F}{\mathbb F}
\newcommand{\RR}{\mathcal L}
\newcommand{\ev}{\operatorname{ev}}
\newcommand{\ord}{\operatorname{ord}}

\newcommand{\Pic}{\operatorname{Pic}}
\newcommand{\cO}{\mathcal O}
\newcommand{\softO}{\widetilde O}
\newcommand{\divisor}{\operatorname{div}}
\DeclareMathOperator{\rank}{rank}
\DeclareMathOperator{\wt}{wt}
\title{Two Fast Encoding Algorithms for AG codes from the Garcia-Stichtenoth Towers}
\author{Mingchao Li}
\date{December 2, 2026}
\hypersetup{pdftitle={Two Fast Encoding Algorithms for AG codes from the Garcia-Stichtenoth Towers},pdfauthor={Mingchao Li}}
\begin{document}
\maketitle

\begin{abstract}
We give two fast encoding algorithms for algebraic-geometry codes derived from the second Garcia--Stichtenoth tower. The first uses elementary abelian unramified covers of a quadratic modification of the tower. Over \(\F_{u^4}\), for every fixed odd prime power \(u\), a Walsh transform gives online encoding and recovery from a legal codeword in \(O_u(n\log n)\) field operations after \(\softO_u(n)\) bit operations of preprocessing from the tower equations. At \(u=19\), the construction gives asymptotic rate \(31/70\) at designed relative distance at least \(1/2\), strictly above the \(19^4\)-ary Gilbert--Varshamov bound. The second algorithm works on the original tower over \(\F_{s^2}\) for every fixed prime power \(s\). It encodes the full one-point evaluation image at every height and pole budget, and recovers messages from error-free words, in \(O_s(n\log n\,M_K(\log n))\) field operations. It uses \(O_s(n)\) fixed data after deterministic polynomial-time preprocessing. The second construction attains the Tsfasman--Vl\u{a}du\c{t}--Zink bound for \(s>2\). The appendix gives an error-sensitive unique decoder for the Walsh family.
\end{abstract}

\section{Introduction}

Algebraic-geometry (AG) codes on towers over a fixed finite field can have rate and relative distance bounded away from zero as their length grows. In certain regimes their parameters exceed the Gilbert--Varshamov (GV) bound \cite{Gilbert,Varshamov,TVZ}. The usual encoding map evaluates a Riemann--Roch function at the points that define the code. A generator matrix makes the definition constructive, but dense multiplication by that matrix costs \(O(nk)\) field operations for a code of dimension \(k\) and length \(n\). The structure of the evaluation map determines whether this cost can be reduced.

The second Garcia--Stichtenoth tower \cite{GS} admits explicit polynomial-time construction of AG generator matrices \cite{ShumEtAl}. Pole-order decompositions give a further way to organize evaluation \cite{MatsumotoEtAl}. Narayanan and Weidner \cite{NW} obtained subquadratic encoding for codes on this tower using spaces with additional finite poles. Related fast encoders use structured plane models \cite{BRS} or towers of Galois covers \cite{LiEtAl}. Couveignes and Gasnier \cite{CG} used the group algebra of an unramified abelian cover to compress the evaluation map. We develop two algorithms with different uses of tower structure. One introduces a large covering group and evaluates in its characters. The other keeps the full one-point code on the original tower and uses local decompositions along its defining steps.

\begin{theorem}[Walsh encoding]\label{thm:walsh}
Fix an odd prime power \(u\), and let \(K=\F_{u^4}\). There is an explicit family of AG codes for which online encoding and recovery from a legal codeword take \(O_u(n\log n)\) operations in \(K\). The encoding data can be computed from the tower equations and code parameters in \(\softO_u(n)\) bit operations. For \(u=19\), the family has a choice of parameters with limiting rate \(31/70\) and designed relative distance at least \(1/2\), strictly above the \(19^4\)-ary GV bound at \(1/2\).
\end{theorem}

\begin{theorem}[Encoding on the original tower]\label{thm:tower}
Fix a prime power \(s\), and let \(K=\F_{s^2}\). At every height \(H\ge0\), let \(D\) consist of all standard completely split points and let \(P\) be the unique point over infinity. For every integer \(\mu\ge0\), the full evaluation image \(C_L(D,\mu P)\) admits online encoding and error-free message recovery in
\[
O_s\!\bigl(n(H+1)M_K(H+1)\bigr)
\]
operations in \(K\). Fixed-factor blocking also gives the bound \(O_s(n\log(2n)M_K(\log(2n)))\). The fixed data use \(O_s(n)\) elements of \(K\) and \(O_s(n)\) indices. They can be computed deterministically in time polynomial in \(n\) after capping the pole budget at the sufficient cutoff \(n+s^{H+1}-1\) for the evaluation image to be \(K^n\). For \(s>2\), these codes attain the TVZ line in rate and designed relative distance.
\end{theorem}

Here \(M_K(L)\ge L\) is a nondecreasing operation bound for a uniform deterministic multiplication algorithm on two polynomials of length at most \(L\) over \(K\). We round nonintegral lengths up. For fixed \(c\), blocking reduces a length-\(\lceil cL\rceil\) product to a constant number of length-\(L\) products and \(O_c(L)\) additions. For example, Cantor--Kaltofen multiplication \cite{CK} gives the bound \(O_s(n\log^2 n\log\log n\log\log\log n)\) for sufficiently large \(n\). The notation \(\softO\) suppresses polylogarithmic factors in \(n\). Constants in \(O_u\) and \(O_s\) may depend on the fixed field parameter. All message coordinates refer to the fixed bases supplied by the algorithms.

\begin{table}[ht]
\centering\small
\begin{tabular}{@{}lll@{}}
\toprule
 & Walsh construction & Original-tower construction\\
\midrule
Alphabet & \(\F_{u^4}\), \(u\) odd & \(\F_{s^2}\), any \(s\)\\
Online encoding and inversion & \(O_u(n\log n)\) & \(O_s(n\log(2n)M_K(\log(2n)))\)\\
Stored field data & \(O_u(n\log n)\) & \(O_s(n)\)\\
Encoding preprocessing & \(\softO_u(n)\) bit operations & deterministic polynomial time\\
Asymptotic parameters & above GV at \(u=19\), \(\delta=1/2\) & TVZ line for \(s>2\)\\
\bottomrule
\end{tabular}
\caption{The two encoding guarantees. Online costs count operations in the alphabet field.}
\label{tab:comparison}
\end{table}

\section{Evaluation codes and tower conventions}\label{sec:background}

Curves are smooth, projective and geometrically connected. For a divisor \(G\), write \(\RR(G)\) for its Riemann--Roch space and \(\ell(G)\) for the dimension. If \(D\) is a sum of distinct rational points disjoint from \(G\), write \(C_L(D,G)=\ev_D\RR(G)\), with \(n=\deg D\). When \(\deg G<n\), evaluation is injective and the designed distance is \(d^*=n-\deg G\). Riemann--Roch gives \(\ell(G)\ge \deg G+1-g\), with equality for \(\deg G>2g-2\). These facts, and the different and trace formulas below, use the conventions of \cite{Stichtenoth}.

Over \(\F_{q^2}\), with \(q\) a prime power, the tower has function fields \(\F_{q^2}(x_0,\ldots,x_j)\) at height \(j\), with
\[
x_{i+1}^q+x_{i+1}=\frac{x_i^q}{1+x_i^{q-1}}.
\]
The degree over the rational field \(\F_{q^2}(x_0)\) is \(q^j\). The pole of \(x_0\) is totally ramified, with one rational place above it. In fact, when \(x_i\) has a simple pole at a place below the next extension, the right-hand side has a simple pole. At a place above it with relative ramification index \(e'\), the valuation equation gives \(q\mid e'\). Hence \(e'=q\) and \(x_{i+1}\) has a simple pole there. The same argument proves the step degree. At a value \(x_0=a\) with \(a^q+a\ne0\), the right-hand side equals the norm of \(a\) divided by its trace, a nonzero element of \(\F_q\). The next equation has \(q\) roots in \(\F_{q^2}\), each of nonzero trace. Each step is unramified there, since the defining polynomial is integral and has derivative \(1\). Consequently \(x_0-a\) is a uniformizer along the entire fiber, and there are \(q^j\) rational points over that value. The genus \(g_j\) satisfies \(g_j/q^j\to q\) \cite{GS}. In Section~\ref{sec:walsh} the tower parameter is \(q=u\) over \(\F_{u^2}\) before the quadratic construction. In Section~\ref{sec:original} it is \(q=s\) over the alphabet \(K=\F_{s^2}\).

\section{Walsh encoding on elementary abelian covers}\label{sec:walsh}

\subsection{Construction and parameters}

Put \(\kappa=\F_{u^2}\), \(K=\F_{u^4}\), \(B\) for a tower curve of height \(i-1\) over \(\kappa\), \(b=g(B)\), \(x=x_0\), and \(d=u^{i-1}\). Let \(O\) be the pole of \(x\). Choose a trace-nonzero value \(a_0\in\kappa\), with fiber \(R_1,\ldots,R_d\), and set \(f=x-a_0\). Let \(X\) be the smooth model of \(y^2=f\) over \(B\), base-changed to \(K\), and let \(P_\infty\) be the point over \(O\). All points of \(S=\{R_1,\ldots,R_d,O\}\) are branch points, and these are all the branch points, since \(d\) is odd. Riemann--Hurwitz gives \(g_X=2b+(d-1)/2\). The other trace-nonzero fibers give \(2(u^2-u-1)d\) rational points on \(X\), since \(\kappa^\times\subseteq K^{\times 2}\).

\begin{lemma}\label{lem:cover}
For \(0\le r\le d-1\) there are \(a_1,\ldots,a_r\in\kappa(B)^\times\) such that adjoining their square roots to \(K(X)\) gives a geometrically connected, unramified Galois cover \(\pi:Y\to X\) with group \(G=(\mathbb Z/2\mathbb Z)^r\). All \(2(u^2-u-1)d\) points above the other trace-nonzero fibers split completely in \(Y\).
\end{lemma}

\begin{proof}
Let \(J=\Pic^0(B)(\kappa)\) and \(c_j=[R_j-O]\). Consider \(\kappa(B)^\times/(\kappa^\times\kappa(B)^{\times 2})\) subject to even valuations off \(S\). The parity map at the \(R_j\) has image
\[
W=\ker\left(\F_2^d\longrightarrow J/2J,\quad
  \epsilon\longmapsto\sum_j\epsilon_jc_j\right).
\]
Indeed, the valuation parity at \(O\) is determined by degree, and the given parity is realizable exactly when \(T=\sum_j\epsilon_j(R_j-O)\) is twice a rational divisor class. The kernel is \(J[2]\), by taking half the divisor of a representative. Rational representatives exist because \(O\) is rational. As \(\dim J[2]=\dim J/2J\) over \(\F_2\), the space has dimension at least \(d\).

The class of \(f\) has the all-one parity vector. Quotient by that class and choose \(r\) independent directions. Independence of these square classes over the algebraic closure, modulo \(f\), follows because odd valuations remain odd and a nonprincipal degree-zero divisor remains nonprincipal by base change of its Riemann--Roch space. Passing to the quadratic extension by \(\sqrt f\) kills precisely the class of \(f\) in geometric square classes. This proves geometric connectedness. Valuations at the points of \(S\) double on \(X\), and all other valuations of the \(a_j\) were even. The outer cover is therefore unramified. At a chosen evaluation point over \(x=\alpha\), take \(v=x-\alpha\) and write \(a_j=v^{2e_j}u_j\) with \(u_j\) a unit on \(B\). Its residue lies in \(\kappa^\times\). The two square roots in \(K\) give the residues of \(v^{-e_j}\sqrt{a_j}\) on the two branches. All signs can be chosen independently, so the fiber splits.
\end{proof}

Select \(m\) of these points on \(X\), choose a lift at each, and let \(D\) consist of all their \(G\)-translates. Put \(h=2^r\), \(n=hm\), \(D_\infty=\pi^*P_\infty\), and \(g_Y=h(g_X-1)+1\). For \(0\le t<m\) use the space \(\RR(tD_\infty)\). Its evaluation is injective, its designed distance is \(n-ht\), and its dimension is \(h(t-g_X+1)\) when \(t\ge 2g_X-1\). We choose \(m=\Theta_u(d)\) and \(r=\Theta(d)\), for example \(r=\lfloor d/4\rfloor\) at all sufficiently large heights. Then \(d=\Theta_u(\log n)\). Since \(g_X/d\to 2u+1/2\), one can choose \(m>g_X\) with a linear margin. Choosing \(t\) strictly between \(g_X\) and \(m\) with linear margins gives positive rate and designed relative distance by Riemann--Roch.

For \(u=19\), take \(m=\lfloor(35/2)g_X\rfloor\) and \(t=\lfloor m/2\rfloor\). Then \(m/d\to2695/4<682\), so the points are available for large \(i\), and \(t\ge2g_X-1\). The rate tends to \(1/2-2/35=31/70\) and \(d^*/n\ge1/2\). If \(Q=19^4\), the entropy is
\[
H_Q(\delta)=\delta\log_Q(Q-1)-\delta\log_Q\delta-(1-\delta)\log_Q(1-\delta).
\]
The integer inequality \(2^{70}(Q-1)^{35}>Q^{39}\) is equivalent to \(H_Q(1/2)>39/70\). Thus the stated rate is strictly above \(1-H_Q(1/2)\).

\subsection{Character evaluation and inversion}

The character group \(G^\vee\) takes values in \(\{1,-1\}\subset K^\times\). The idempotents of \(K[G]\) decompose \(\pi_*\cO_Y\) into character line bundles on \(X\). These have trivial tensor squares, as one sees after an \'{e}tale trivialization. Thus each component of \(\RR(jD_\infty)\) is the space of sections of a line bundle of degree \(j\), with dimension at most \(j+1\). For \(j\ge2g_X-1\) the dimensions all equal \(j-g_X+1\).

Let \(B_\chi\) be the \(m\)-by-\(k_\chi\) matrix of a fixed basis of the \(\chi\)-component at the selected lifts. Its evaluation on the orbit is obtained by multiplying a lift value by \(\chi(g)\), so \(B_\chi\) has full column rank by injectivity of evaluation. Store a left inverse \(L_\chi\). For the input \(v_\chi\) in character coordinates set \(z_{i,\chi}=(B_\chi v_\chi)_i\), and output
\[
c_{i,g}=\sum_{\chi\in G^\vee}\chi(g)z_{i,\chi}.
\]
The matrix \(W_G=(\chi(g))_{\chi,g}\) satisfies \(W_GW_G^{\mathsf T}=hI\). Its butterfly circuit takes \(O(hr)\) additions and subtractions per orbit. Inversion applies the inverse Walsh transform and then the maps \(L_\chi\). If all \(k_\chi=k\), a group-indexed input can be converted to character coordinates by \(k\) more Walsh transforms. The short matrices cost \(O(m\sum_\chi k_\chi)\), and the transforms cost \(O(nr)\). With \(\sum_\chi k_\chi\le n\), the total is \(O_u(n\log n)\) operations. The stored matrices use \(O(nm)\) field elements and the working storage is \(O(n)\) field elements. Reversing the linear circuit gives the transposed maps with the same asymptotic cost.

\subsection{Computing the cover and the character data}

We describe the preprocessing over the fixed field \(\kappa\). The tower basis consists of the monomials in \(x_1,\ldots,x_{i-1}\) with each exponent less than \(u\). Each \(x_j\) has pole divisor of degree at most \(d\), since the rational functions in each adjacent relation have degree \(u\) and their degrees agree after pullback to \(B\). Basis monomials and products of a bounded number of them have pole degree \(O_u(d\log(2d))\). The trace Gram matrix of this basis is nonsingular by separability. The trace of a function has pole degree bounded by its pole degree upstairs by using the maximum required bound over the extensions of each bottom place. Rational linear algebra with the trace matrix therefore bounds the heights of the structure constants polynomially in \(d\). They can be found by successive reductions using the tower relations, with inversion in the lower field by linear algebra.

One obtains a primitive element from \(\theta=\sum_{j=1}^{i-1}c^{j-1}x_j\), with \(c\in\kappa[x]\). For each pair of distinct embeddings, agreement excludes at most \(i-2\) values of \(c\), since the resulting polynomial in \(c\) is nonzero. Trying more than \((i-2)\binom d2\) polynomials of degree \(O_u(\log(2d))\) and testing the degree of the minimal polynomial finds a primitive element. The rational case is immediate. Clearing denominators and taking the primitive part gives a geometrically irreducible plane model of polynomial degree. The point-counting algorithm of Lauder and Wan \cite[Corollary 3]{LW} computes the class number \(M=|J|\) in \(\operatorname{poly}_u(d)\) bit operations, since the characteristic is fixed. The Weil bound gives \(O_u(b+1)\) bits for \(M\). Write \(M=2^vM_{\rm odd}\).

\paragraph{Generating the \(2\)-primary subgroup.}
For \(b\ge1\), let \(j_0\) be the least positive integer with \(|\kappa|^{j_0}>(4b-2)^2\). Use the classes \([Q-(\deg Q)O]\) of all closed points \(Q\) with \(\deg Q\mid j_0\) and \(j_0/\deg Q\) odd. These classes generate \(J/2J\). To see this, take a nonzero element of \(J[2]\), represented by a rational divisor \(V\) with \(\divisor(a)=2V\). The cover defined by \(\sqrt a\) is geometrically connected and unramified. Twist its constant so \(O\) splits. If \(S_Q\) denotes the quadratic sign of the normalized unit residue of \(a\) at \(Q\), the Frey--R\"uck pairing with \([Q-(\deg Q)O]\) has sign \(S_Q S_O^{-\deg Q}\). This follows from the norm formula for the pairing, moving the divisor if necessary by weak approximation. By perfectness of this pairing \cite[Section 3.6]{Bruin}, every nontrivial character of \(J/2J\) occurs this way. Over \(\F_{|\kappa|^{j_0}}\), the nontrivial quadratic twist of the normalized cover has a rational point by the Hasse--Weil bound, since its genus is \(2b-1\). Its image is inert for the normalized cover over that field. The degree of the underlying point divides \(j_0\), and the extension degree is odd because the negative sign persists. Thus some chosen class detects the character. For \(b=0\) the group is trivial.

Multiplication by \(M_{\rm odd}\) sends the probes to generators of the \(2\)-primary group \(J_2\), since they span \(J_2/2J_2\). Obtain cyclic coordinates by processing generators in decreasing order. For an element of order \(2^j\), use the pairing signatures of its top element \(2^{j-1}c\in J[2]\). Keep the element when its signature is independent of those already chosen. Otherwise subtract a combination of chosen elements scaled to order \(2^j\). The replacement has smaller order. The process preserves the generated subgroup. Independence of the top elements proves the resulting cyclic sum is direct, by multiplying a proposed relation down to the highest nonzero orders. The product of the orders is \(2^v\). The same elimination expresses any supplied element of \(J_2\) in these coordinates.

\paragraph{Effective divisor arithmetic.}
Integral bases on the \(x\) and \(1/x\) charts are obtained from the separable plane model using \cite[Lemma B.2]{EH}. To find the places above a bottom prime \(\lambda\), work in the quotient of the integral closure by \(\lambda\). Its dimension over the bottom residue field is \(d\). The nilradical is the kernel of the \(p^{a}\)-power map for \(p^{a}\ge d\), with \(p=\operatorname{char}\kappa\). The Frobenius-fixed subalgebra of the reduced quotient is a product of copies of \(\F_p\), one per residue-field factor. Simultaneous eigenspaces for multiplication by a basis of this subalgebra recover the factors. This yields the prime ideals and their residue fields. Bottom factorizations can use fixed-characteristic polynomial factorization \cite{NG}. Only bottom primes of degree at most \(j_0\) are needed for the probes, and \(|\kappa|^{j_0}=O_u((b+1)^2)\).

At an upstairs prime \(\mathfrak p\), choose a uniformizer from \(\mathfrak p\setminus\mathfrak p^2\). For a function expressed as a quotient of integral elements, find their valuations by membership in powers of \(\mathfrak p\). Bounded representation heights bound these valuations polynomially. Candidate primes for zeros and poles are obtained by factoring the bottom norms on the two charts. To find a normalized unit residue, multiply one integral element by a power of the uniformizer so the numerator \(A_1\) and denominator \(A_2\) both have valuation \(j\), and solve \(A_1-cA_2\equiv0\bmod\mathfrak p^{j+1}\) for \(c\) in the residue field. This is linear algebra in spaces of polynomial dimension.

For a divisor \(\Delta=\sum_Q n_QQ\) on \(B\), let \(R_{\rm fin}\) and \(R_\infty\) be the integral closures in \(\kappa(B)\) of \(\kappa[x]\) and \(\kappa[1/x]_{(1/x)}\), respectively. Use the fractional ideals
\[
 I_{\rm fin}(\Delta)=\prod_{Q\nmid\infty}\mathfrak p_Q^{-n_Q},
 \qquad
 I_\infty(\Delta)=\prod_{Q\mid\infty}\mathfrak p_Q^{-n_Q},
\]
where \(\mathfrak p_Q\) denotes the prime ideal of the corresponding integral closure. Thus membership in the intersection is equivalent to \(\ord_Q(f)\ge -n_Q\) at every place, giving \(\RR(\Delta)=I_{\rm fin}(\Delta)\cap I_\infty(\Delta)\). Compute the two ideal bases by fractional-ideal arithmetic as in the proof of \cite[Theorem B.9]{EH}, then apply the Hess intersection algorithm \cite{Hess} as given in \cite[Algorithm B.6 and Proposition B.7]{EH}. In the compatible bases \(a_i\) of \(I_{\rm fin}(\Delta)\) over \(\kappa[x]\) and \(b_i\) of \(I_\infty(\Delta)\) over \(\kappa[1/x]_{(1/x)}\), one has \(a_i=x^{-\lambda_i}b_i\). Thus \(\sum_i c_i(x)a_i\) belongs to the intersection exactly when all \(c_i\) are polynomials with \(\deg c_i\le\lambda_i\) for each nonzero coefficient. The output basis consists of the functions \(x^v a_i\) for \(0\le v\le\lambda_i\). These operations take polynomial time in the model size and divisor height.

For degree-zero divisor arithmetic, take a nonzero \(f\in\RR(A+bO)\) for a representative \(A\). Such an \(f\) exists by Riemann--Roch because \(\deg(A+bO)=b\). Then \(E=\divisor(f)+A+bO\) is effective of degree \(b\), so \(E-bO\) is an equivalent representative of height at most \(b\). Reduction after every addition gives a polynomial bound for binary scalar multiplication. Computing orders in \(J_2\) uses at most \(v\) doublings and degree-zero principal-divisor tests per order. Each order reduction in the cyclic-coordinate algorithm decreases the exponent, and all calculations for \(J_2\) take \(\operatorname{poly}_u(d)\) bit operations.

\paragraph{Kummer representatives and matrices.}
Compute the parities in Lemma~\ref{lem:cover} by expressing the projections \(M_{\rm odd}c_j\) in \(J_2\) and reducing modulo \(2\). For a basis parity direction with divisor \(T=\sum_j\epsilon_j(R_j-O)\), obtain \(A\in J_2\) with \(2A=M_{\rm odd}[T]\). Then \([V]=((M_{\rm odd}+1)/2)[T]-A\) satisfies \(2[V]=[T]\). An element of \(\RR(2V-T)\) supplies a function with divisor \(T-2V\). Even-parity directions come from the top elements of the cyclic groups. Choose the parity basis to include the all-one vector, represented by \(f\), and discard it to form the quotient. The resulting \(r\) independent generators \(a_j\) can be chosen with divisor heights \(O(d+b)\).

For a character \(\chi\), let \(\chi_j\) be its value on the sign change of \(\sqrt{a_j}\). Put \(a_\chi=\prod_{\chi_j=-1}a_j\) and \(z_\chi=\prod_{\chi_j=-1}\sqrt{a_j}\). Write \(\divisor_B(a_\chi)=2E_\chi+U_\chi\) with \(U_\chi\) having coefficients \(0\) or \(1\). Set \(\epsilon=(U_\chi)_O\) and \(F_0=-(d+1)O/2\). A character component consists of \(z_\chi(A+yB_1)\), with
\[
\begin{split}
A&\in \RR\bigl(E_\chi+\lfloor(t+\epsilon)/2\rfloor O\bigr),\\
B_1&\in \RR\bigl(E_\chi+F_0+U_\chi+\lfloor(t+1-\epsilon)/2\rfloor O\bigr).
\end{split}
\]
At a branch place of \(X/B\), base valuations double, \(z_\chi\) contributes \(2(E_\chi)_Q+(U_\chi)_Q\), and \(y\) contributes \(2(F_0)_Q+1\). At every other finite place \(y\) is a unit and \(z_\chi\) contributes \((E_\chi)_Q\). The pole allowance at \(O\) becomes \(t\) on \(X\). These local conditions give the two divisors. The quadratic involution preserves regularity and the pole allowance, so the even and odd parts can be checked separately.

The divisor heights are \(O_u(d^2)\). Compute bases on \(B\), extend scalars to \(K\), and evaluate at the reference lifts. If \(a_\chi\) has valuation \(2e\) at a point over \(x=\alpha\), use \(v=x-\alpha\) and compute the residues of \(v^e A\) and \(v^e B_1\). The residue of \(v^{-e}z_\chi\) is the product of the chosen normalized roots of the generators. Along with the selected residue of \(y\), these give the entries of \(B_\chi\). Computing its left inverse also takes polynomial time in \(d\). Total preprocessing is \(\operatorname{poly}_u(d)+2^r\operatorname{poly}_u(d)=n(\log n)^{O_u(1)}\) bit operations. This finishes the proof of Theorem~\ref{thm:walsh}.
\section{Encoding full one-point codes on the original tower}\label{sec:original}

\subsection{The inverse different and a normalized basis}

Fix \(s\) and \(K=\F_{s^2}\). Set \(x=x_0\), \(L(T)=T^s+T\), \(A=\ker(L:K\to K)\), \(R(T)=T^s/(1+T^{s-1})\), and \(F_j=K(x_0,\ldots,x_j)\). Put \(d_j=s^j\) and let \(P_j\) be the place over infinity at level \(j\). A finite base value is good if it belongs to \(K\setminus A\). The finite bad places are the places above \(A\). At height \(H\), put \(d=d_H\), \(P=P_H\), and let \(D\) be the sum of the points in the \(t=s^2-s\) good fibers. Thus \(n=td\).

\begin{lemma}\label{lem:ramification}
Each relative step is Galois of degree \(s\), with group acting by translations by \(A\). All good fibers split completely. At a ramified relative step the index is \(s\) and the different exponent is \(2(s-1)\). Over \(K(x)\) the different exponent at a place of ramification index \(e_Q\) is \(2(e_Q-1)\). At level \(j\), the sum \(b_j\) of the degrees of the finite bad places is \(O_s(s^{j/2})\).
\end{lemma}

\begin{proof}
The assertions at infinity and over good values follow from Section~\ref{sec:background}. Translation by \(A\) accounts for the \(s\) automorphisms. Away from \(A\) and infinity the relative defining equations are integral and have derivative \(1\), since nonzero trace of a finite residue persists at every step. At a nonzero bad value the first right-hand side has a simple pole, and simple poles persist along the ramified chain.

For the branches above zero, on the branch with all residues zero up to \(x_i\), the valuation of \(x_i\) is \(s^i\). This follows from the degree-one term of \(L\) and the order \(s\) of \(R\) at zero. Suppose the first nonzero residue is \(a\in A\setminus\{0\}\) at \(x_i\), \(i\ge1\). Write \(u=x_i-a\), \(C=a^{s+1}\), and \(\psi(T)=T^{s-2}/(1+T^{s-1})\). Since \(L(x_i)=L(u)=R(x_{i-1})\), we have \(L(1/x_{i-1})=1/L(u)\). Expanding \((a+u)^{s+1}\) using \(a^s=-a\) gives
\begin{equation}\label{eq:first-zero-branch-translate}
R(x_i)-L(C/x_{i-1})
=\frac{(a+u)^{s+1}-C}{L(u)}
=R(u)+a\frac{u^s-u}{u^s+u}.
\end{equation}
After canceling \(u\) in the last fraction, the right side is regular with residue \(-a\). At subsequent steps, when \(x_j=C/x_k+w\) with \(k>0\) and \(w\) regular, the identities \(R(v)=v-\psi(1/v)\) and \(L(1/x_{k-1})=R(1/x_k)\) give
\[
R(x_j)-L(C/x_{k-1})=w+C\psi(x_k)-\psi(1/x_j).
\]
Starting with \eqref{eq:first-zero-branch-translate} and iterating the second identity gives \(x_{i+\ell}=C/x_{i-\ell}+w_\ell\) with \(w_\ell\) integral for \(1\le\ell\le i\). Each translated defining polynomial is monic with integral coefficients and derivative \(1\), so the steps through \(F_{2i}\) are unramified on this branch. There \(x_{2i}=C/x_0+w_i\) has a simple pole because \(x_0\) is still a uniformizer. The step \(F_{2i+1}/F_{2i}\) and all subsequent steps on the branch are totally ramified, by the simple-pole argument at infinity. The number of geometric branches above zero at level \(j\) is therefore at most \(1+(s-1)\sum_{i=1}^j s^{\min(i,j-i)}\). This is \(O_s(s^{j/2})\), including the constant contribution from the other bad values. Counting geometric branches gives the sum of degrees asserted.

At a ramified step with a translated generator \(Y\) having a simple pole, \(1/Y\) is a uniformizer. Each nonzero translation changes this uniformizer by a term of order \(2\). The Galois different formula gives \(2(s-1)\). Transitivity of the different gives \(2(e_Q-1)\) over \(K(x)\).
\end{proof}

Put \(B_j=\sum_{Q\text{ finite}}(e_Q-1)Q\). Let \(J_j\) be the fractional \(K[x]\)-module with local conditions \((J_j)_Q=\pi_Q^{1-e_Q}\cO_Q\) for finite \(Q\), where \(\pi_Q\) is a uniformizer. The different formula makes \(J_j\) the square root of the inverse different. It is self-dual for the trace pairing, since the trace dual of a fractional ideal is its inverse times the inverse different. Moreover,
\begin{equation}\label{eq:genus}
\divisor(dx)=2(B_j-P_j),\qquad
g_j=\deg B_j=sd_j-b_j.
\end{equation}
For the second equality each bad value contributes \(d_j\) to the sum of \(e_Q\deg Q\). The formula for \(\divisor(dx)\) follows by adding the different to the pullback of \(\divisor(dx)\) on the rational base.

\begin{lemma}\label{lem:acyclic}
For \(\Theta_j=B_j-P_j\), both \(H^0(X_j,\cO_{X_j}(\Theta_j))\) and \(H^1(X_j,\cO_{X_j}(\Theta_j))\) vanish.
\end{lemma}

\begin{proof}
At level zero the divisor is minus the point at infinity. At a higher level any nonzero section space contains a nonzero invariant for the relative translation group. Indeed, the operators obtained by subtracting the identity from the generators commute and are nilpotent in characteristic \(p\). Their common kernel on any nonzero stable space is nonzero. An invariant lies in \(F_{j-1}\). If a finite place has lower index \(e\) and relative index \(e'\), its lower valuation is at least \(\lceil(1-e'e)/e'\rceil=1-e\). Positive valuation at infinity also descends. Thus a nonzero invariant would give a nonzero section at level \(j-1\). This proves \(H^0=0\), and \(2\Theta_j=\divisor(dx)\) gives \(H^1=0\) by Riemann--Roch.
\end{proof}

Let \(W_j=\RR(B_j+(d_j-1)P_j)\). By Lemma~\ref{lem:acyclic}, the Laurent coefficients from \(1-d_j\) through \(0\) at \(P_j\) identify \(W_j\) with \(K^{d_j}\). The monomials \(x_1^{i_1}\cdots x_j^{i_j}\) with \(0\le i_a<s\) have distinct pole orders \(0,\ldots,d_j-1\) at \(P_j\), since the pole order of \(x_a\) is \(s^{j-a}\). Let \(\gamma_{j,i}\) be the unique member of \(W_j\) matching the indicated Laurent coefficients of the monomial of pole order \(i\). These form a \(K\)-basis \(\Gamma_j\) of \(W_j\) and a \(K[x]\)-basis of \(J_j\). Indeed, multiplication by \(x\) raises the pole order by \(d_j\), so the functions \(x^v\gamma_{j,i}\), \(v\ge0\), cancel the leading terms of any element of \(J_j\) order by order. The remainder of positive valuation at \(P_j\) vanishes by Lemma~\ref{lem:acyclic}. Distinct pole orders give independence.

Let \(G_j\) be the trace Gram matrix of \(\Gamma_j\). For a generator \(y\) of a relative step, the sum of \(y^k\) over its translates is zero for \(0\le k\le2s-2\), except for \(k=s-1\) and \(k=2s-2\), where it is \(1\) and \(-1\), respectively. This follows by summing powers of \(A\) up to \(s-1\), then using \(y^s=L(y)-y\) for the higher powers. The Gram matrix of the monomials is the tensor product of this fixed \(s\)-by-\(s\) block at every step. The block is invertible by its antidiagonal \(1\)'s and zeros below the pole-order sum \(s-1\). The matrix for \(\Gamma_j\) is the same. Its traces are integral at finite places by self-duality. At infinity they are integral by the trace valuation bound for the different. Replacing the normalized functions by the monomials changes a product by a term of valuation at least \(2-d_j\), whose trace has valuation at least
\[
\left\lfloor\frac{2-d_j+2(d_j-1)}{d_j}\right\rfloor=1
\]
downstairs. Since the compared traces are constants, their difference vanishes. Applying \(G_j\) or its inverse by tensor factors costs \(O_s(d_j(j+1))\).

Write \(V_{j,a}\) for evaluation of \(W_j\) in \(\Gamma_j\)-coordinates on a good fiber \(a\). Specialization of the trace gives
\begin{equation}\label{eq:trace-gram}
V_{j,a}^{\mathsf T}V_{j,a}=G_j,\qquad
V_{j,a}^{-1}=G_j^{-1}V_{j,a}^{\mathsf T}.
\end{equation}

\subsection{Fast evaluation in the normalized basis}

Fix a good auxiliary value \(b\), let \(z=x-b\), \(\phi=L(x)\), and \(k=s+1\). At a step \(F_j\subset F_{j+1}\), put \(y=x_{j+1}\). At each finite bad place \(Q\), choose the local translate \(y+\lambda_Q\) from the proof of Lemma~\ref{lem:ramification}. It is integral at an unramified step or has a simple pole at a ramified step. By Lemma~\ref{lem:acyclic} and the principal-part exact sequence for \(\cO(\Theta_j)\), there is a unique \(w\) satisfying
\[
w\equiv z^k\lambda_Q/\phi\bmod (J_j)_Q\quad(Q\mid A),\qquad
w\in(J_j)_Q\quad(Q\text{ finite otherwise}),\qquad
\ord_{P_j}(w)\ge1.
\]
For the exact sequence use an effective finite divisor bounding the prescribed principal parts relative to \(\cO(\Theta_j)\). Set \(g_b=\phi w/z^k\) and \(Y=y+g_b\). At a bad place, \(\ord_Q(\phi)=e_Q\), so \(g_b-\lambda_Q\in\pi_Q\cO_Q\). The function \(g_b\) is regular at other finite places except over \(b\), where its poles have order at most \(k\). It also satisfies \(\ord_{P_j}(g_b)\ge d_j+1\).

At every finite base place other than \(b\), the powers \(1,Y,\ldots,Y^{s-1}\) decompose the upper local module as the direct sum of their products with the lower \(J_j\). At an unramified step this is the integral power basis of a monic equation with derivative \(1\). At a ramified step the valuations of \(Y^if_i\) are distinct modulo \(s\). The inequality \(s\ord_Q(f_i)-i\ge1-se_Q\) is equivalent to \(\ord_Q(f_i)\ge1-e_Q\) for \(0\le i<s\).

Let \(D_{j,b}\) be the reduced fiber above \(b\). For \(B,U\ge0\) the recursive problem has function space
\[
W_j(b,B)=\RR(\Theta_j+d_jP_j+BD_{j,b}).
\]
The input gives the nonpositive Laurent coordinates at \(P_j\) in tower-monomial coordinates and the coefficients of \(z^{-B},\ldots,z^{-1}\) at the points above \(b\). These data specify a unique function by Lemma~\ref{lem:acyclic}. For a good target \(a\ne b\), the output gives its fiber values and its coefficients of \(z^{-B},\ldots,z^{U-1}\) above \(b\). At level zero the function is the input constant plus the prescribed principal part in \(z\).

At a higher level write \(f=\sum_{i=0}^{s-1}Y^i f_i\). The coordinates at infinity split by the exponent of the last generator. Indeed, in powers of \(y\) the summands have valuations distinct modulo \(s\). Comparing \(f\) with its tower-monomial representative shows that the difference of each lower coefficient has positive valuation. Replacing \(y\) by \(Y\) preserves these coordinates because \(g_b\) vanishes to order at least \(d_{j-1}+1\) on the lower level and the lower pole orders are at most \(d_{j-1}-1\).

Above \(b\), the upper series of \(Y\) on the branches over one lower branch are \(u+\eta\), \(\eta\in A\), with \(u\) of pole order at most \(k\). Vandermonde inversion in \(\eta\) gives the prescribed negative parts of
\[
H_r=\sum_{i=r}^{s-1}\binom{i}{r}u^{i-r}f_i,\qquad 0\le r<s.
\]
Process \(r=s-1,\ldots,0\). Pad the prescribed negative part of \(H_r\) with zeros below exponent \(-B\), subtract the contributions of the higher \(f_i\), and pass the resulting negative part of \(f_r\) to its child. The child widths are
\begin{equation}\label{eq:widths}
B_r=B+(s-1-r)k,\qquad U_r=U+rk .
\end{equation}
For \(i>r\), the lowest possible exponent of \(u^{i-r}f_i\) is \(-B_i-(i-r)k=-B_r\), and to compute through exponent \(U-1\) it suffices to know \(f_i\) through \(U-1+(i-r)k\le U_i-1\). Thus all required coefficients have been returned by earlier children. Combine the outputs over \(a\) with the fixed powers of \(Y\) there, and recover the series over \(b\) by the forward Vandermonde matrices. The construction satisfies the prescribed conditions over \(b\), at infinity and elsewhere by the local decomposition above. Uniqueness follows again from Lemma~\ref{lem:acyclic}.

At the root start with \((B,U)=(0,0)\). At depth \(l\), \(B+U=(s-1)kl\). The lower tower degrees, counted over all calls at that depth, sum to \(d\). The cost excluding child calls is \(O_s(d)\) convolutions of length \(O_s(l+1)\) and \(O_s(d(l+1))\) other operations. Leaf evaluations fit the same bound by Horner evaluation. The total is \(O_s(d(H+1)M_K(H+1))\).

Transposition has the same complexity. For a full multiplication matrix \(C_{ij}=a_{i-j}\) with fixed \(a\) padded by zeros, reverse the output covector, convolve it with \(a\), and read the reversed output entries to obtain \(C^{\mathsf T}\). When a window is retained in the forward map, insert zeros outside the window before this operation. Reverse the other linear maps in order and sum covectors at the copies of an input. Equation~\eqref{eq:trace-gram} now gives the inverse fiber map at the same cost. Two choices of \(b\) cover every good target, and the number of good targets is fixed for fixed \(s\).

\subsection{Removing the finite poles}

For \(a\in A\) and \(Q\mid a\), define the leading class of \(f\in(J_j)_Q\) as \(\ell_Q(f)=(\pi_Q^{e_Q-1}f)\bmod\pi_Q\). Write \(E_{j,a}\) for their joint map on \(W_j\). The preceding recursion computes these classes in place of the good-fiber values, using the same auxiliary windows. At an unramified step take \(\pi_{Q'}=\pi_Q\). For \(f=\sum_iY^if_i\) the upper leading class is \(\sum_i\overline Y^{\,i}\ell_Q(f_i)\), with the residue embedding understood. At a ramified step take \(\pi_{Q'}=1/(y+\lambda_Q)\). Only \(Y^{s-1}f_{s-1}\) can contribute at the leading index, and
\[
\ell_{Q'}(f)=
\overline{\left(\frac{\pi_{Q'}^s}{\pi_Q}\right)}^{e_Q-1}
\ell_Q(f_{s-1}),
\]
since \(\overline{\pi_{Q'}Y}=1\). At the bottom the leading class is the value of the constant and principal-part expression at \(a\). In \(K\)-coordinates the fixed transition from level \(i\) to \(i+1\) has at most \(b_{i+1}\) rows and \(sb_i\) columns, so it costs \(O_s(s^i)\) operations. Summing with multiplicity through the recursion preserves the good-fiber bound, also for the transpose.

At height \(H\), omit the level subscript on \(J_H\) and \(W_H\). The \(K[x]\)-basis \(\Gamma_H\) identifies \(W\) with \(J/(x-a)J\). The induced trace pairing is perfect by self-duality. Locally \((x-a)J_Q=\pi_Q\cO_Q\), and the leading-class map on \(J_Q/\pi_Q\cO_Q\) is surjective. The ordinary residue space \(\cO_Q/\pi_Q\cO_Q\) annihilates the local kernel because products with \(\pi_QJ_Q\) have valuation at least \(2-e_Q\) and their traces are divisible by \(x-a\) by the different formula. The dimensions agree. Let \(L_a\) be the fixed map identifying an ordinary residue vector \(r_a\) with its functional on leading classes. Then \(q_a\in W\) with coordinate vector
\[
G_H^{-1}E_{H,a}^{\mathsf T}L_a r_a
\]
is regular over \(a\) and has ordinary residues \(r_a\) there. All the \(L_a\) maps together have \(O_s(b_H^2)=O_s(d)\) entries.

For \(r=(r_a)_{a\in A}\) define the lift \(f_r=\sum_{a\in A}\phi q_a/(x-a)\). The polynomial \(\phi/(x-a)\) equals \(1\) at \(a\) and vanishes at each other bad value. Thus \(f_r\) is regular at all finite places, has the prescribed residues, and has pole order at most \(sd-1\) at \(P\). The ideal of functions regular at all finite places and vanishing at the finite bad places is \(\phi J\). It follows that every function regular at finite places has a unique expression
\begin{equation}\label{eq:rr-decomp}
f=\phi u+f_r,\qquad u\in J.
\end{equation}
The pole-order ranges are disjoint, since no nonzero \(u\in J\) has positive valuation at \(P\). By elimination on the lifts, choose a residue basis whose lifts have distinct pole orders. The \(\phi u\) basis consists of the \(\phi x^v\gamma_{H,i}\) of pole order \(sd+vd+i\). Together these give a complete basis of \(\RR(\mu P)\) by retaining all directions of pole order at most \(\mu\).

\subsection{Encoding and recovering the message}

The polynomial \(\chi(x)=\prod_{a\notin A}(x-a)=(x^{s^2}-x)/\phi=\phi^{s-1}-1\) has divisor \(D-nP\) and equals \(-1\) at the bad values. The evaluation kernel on \(\RR(\mu P)\) is \(\chi\RR((\mu-n)P)\). First assume \(\mu<n+sd-1\). In \eqref{eq:rr-decomp}, write \(u\) in the basis \(\Gamma_H\) with coefficient polynomials of degree less than \(t\). The contribution of \(\phi u\) to the code is injective, by \eqref{eq:trace-gram} and interpolation on the \(t\) good values. The projection of the evaluation kernel to the bad residue coordinates is an isomorphism onto the directions whose lift has order at most \(\mu-n\). Indeed, \(\mu-n<sd\), so every element of \(\RR((\mu-n)P)\) is a lift, and multiplication by \(\chi\) acts as \(-1\) on its residues. Deleting those directions from the input yields a basis of the full evaluation image.

For forward encoding compute the \(q_a\) in \(\Gamma_H\)-coordinates and specialize the polynomial coefficients of \(u\) at each good \(c\). Apply \(V_{H,c}\) to the coordinate vector for \(u(c)+\sum_{a\in A}q_a/(c-a)\), then multiply by \(\phi(c)\). The residue-basis change and base polynomial work beyond the fiber maps cost \(O_s(n)\).

For inversion divide by \(\phi(c)\) on each good fiber, apply \(V_{H,c}^{-1}\), and interpolate the \(d\) coordinate polynomials on the \(t\) good values. This recovers \(u+\sum_{a\in A}q_a/(x-a)\) modulo \(\chi\), in the \(\Gamma_H\)-basis. Read its coordinates outside the allowed \(u\)-window. The resulting projection on residue directions has kernel exactly the deleted directions, since a zero projection means the entire residue contribution can be canceled by a legal \(u\). Choose a square nonsingular row minor on the retained residue directions during preprocessing. Recover the residue input from those rows, compute and subtract its contribution, and read the \(u\)-coordinates. The fixed minor has \(O_s(b_H^2)\) entries.

For \(\mu\ge n+sd-1\) the code is \(K^n\). In fact \eqref{eq:rr-decomp} gives dimension \(b_H+v-sd+1\) at every budget \(v\ge sd-1\). The dimensions at \(\mu\) and \(\mu-n\) differ by \(n\), so \(n+sd-1\) is a sufficient cutoff for using the standard basis of \(K^n\).

\subsection{Precomputation and storage}

The expansions needed to build the algorithm can be computed in time polynomial in \(n\) and their precision. Here are explicit bounds for the required field, expansions and systems.

\paragraph{Places and local arithmetic.}
The good branches and totally ramified chains introduce no new residue generators. Above zero, \eqref{eq:first-zero-branch-translate} and the subsequent translation identity give residue equations of the form \(L(w_1)=-a\) and \(L(w_{l+1})=w_l+(C-1)\psi(0)=w_l\) with \(a\in A\). The last equality holds since \(\psi(0)=0\) for \(s>2\) and \(C=1\) for \(s=2\). Thus they lie in the kernel of an iterate of \(L\) of length at most \(H+1\). If \(p^v\) is the least power of the characteristic at least \(H+1\), then \(L^{\circ p^v}(T)=T^{s^{p^v}}+T\). The field \(\F_{s^{2p^v}}\) suffices to enumerate the branches and group them into closed places by Frobenius. Its cardinality is \(n^{O_s(1)}\), so direct enumeration and construction by testing irreducible polynomials are polynomial-time for fixed \(s\). For a place of degree \(r\) the residue field is the kernel of \(z\mapsto z^{|K|^r}-z\) in this common field. Use \(x-a\) or \(1/x\) at the bottom, inherit parameters at unramified steps, and use the reciprocal of the translated simple-pole generator at ramified steps.

\paragraph{Example (\(s=3\)).}
Over \(K=\F_9\), consider the branch with \(x_0=0\) and \(x_1=a\), where \(a\ne0\) and \(a^3=-a\). The residue \(w\) of \(x_2-C/x_0\) satisfies \(w^3+w=-a\), so \(w^9=w+2a\). The three roots form one orbit under the \(9\)-power Frobenius, yielding a single degree-\(3\) place of \(F_2\) above the specified place of \(F_1\).

\paragraph{Precision.}
For \(N\ge d+2\), expansions through absolute precision \(N\) at the required places can be computed using intermediate precision \(O_s(N+(H+1)(d+1))\). Each tower variable on \(F_j\) has pole and zero degrees at most \(d_j\), by comparing the degrees of the two rational maps in each relation. Each local translate uses \(0\) or a term of the form \(-C/x_k\), so its valuations are bounded in absolute value by \(O_s(d)\). At one step form \(u(v)=R(x_j)+L(\lambda_Q)\) in the lower parameter \(v\). Products and inversions of the terms lose at most \(O_s(d+1)\) absolute precision even if the principal parts cancel. At an unramified step the chosen residue and derivative \(1\) determine the coefficients of \(Y_0=y+\lambda_Q\) recursively from \(L(Y_0)=u\). At a ramified step put \(Z=1/Y_0\) and \(A_0(v)=1/u(v)\). Since \(A_0\) has a nonzero linear coefficient, invert it under composition to obtain
\[
v=A_0^{\langle-1\rangle}\!\left(\frac{Z^s}{1+Z^{s-1}}\right).
\]
Knowing \(A_0\) through lower precision \(m\) gives \(v\) through order \(sm\). Substitution in a lower series of pole order at most \(d\) gives upper precision at least \(sm-s(d+1)\) by writing \(v=Z^s\) times a unit and accounting for the shift by the maximum pole order. Reserving \(O_s(d+1)\) extra absolute precision per level suffices in either case. There are only polynomially many branches and coefficients, and even direct series arithmetic takes polynomial time.

\paragraph{Global systems.}
The tower monomial basis and its trace dual have poles of order at most \((s-1)Hd\) at finite places and at most \(d_j-1\) at \(P_j\). The dual comes from the constant tensor Gram matrix. To express an unknown \(\gamma_{j,i}\) or \(w\), multiply its product with the dual monomials by \(\phi^{m_0}\), where \(m_0=((s-1)H+2)d\). This clears finite poles, since each unknown has pole order at most \(2d\) at any finite place and all finite poles lie over \(A\). The trace of each resulting product is a polynomial in \(x\) of degree at most \(sm_0+2\), by integrality after scaling by \(x^{-sm_0-2}\) at infinity. Thus the unknown lies in the span of \(\phi^{-m_0}x^j\) times tower monomials for \(0\le j\le sm_0+2\). Impose the local conditions and the infinity coefficients by linear algebra over \(K\), using the chosen extension for residue coordinates. Each column has valuation shifts \(O_s((H+1)(d+1)^2)\), so the precision bound above applies with polynomial \(N\), also for the products by \(\phi\), \(\phi/(x-a)\) and \((x-b)^{-k}\) used in constructing the fixed data. Lemma~\ref{lem:acyclic} ensures the systems have the specified unique solutions in function coordinates.

\paragraph{Fixed maps.}
Compute the auxiliary convolution coefficients and good-fiber multipliers from the expansions of \(g_b\) and \(y\). The bad-place transitions use integral residues or leading coefficients of the ramified parameter conversions. To construct \(L_a\), compute the matrix of \(E_{H,a}\) on \(\Gamma_H\). Let \(S_a\) be the coordinate matrix of the lifts in \(W\) that are regular above \(a\) with specified ordinary residues. These lifts are determined by their classes in \(J/(x-a)J\). Compute them by imposing the negative-coefficient and residue conditions, then solve \(E_{H,a}^{\mathsf T}L_a=G_H S_a\). The annihilator characterization proves consistency and surjectivity of \(E_{H,a}\) proves uniqueness. The pole-order flag is obtained by elimination on the lifts at infinity. The inversion minor is found by reducing the known residue contributions modulo \(\chi\) and eliminating on the projection outside the allowed \(u\)-window. All matrices constructed during these steps have polynomial size.

The online data for tower level \(j\) require \(O_s(s^j(H-j+1))\) field elements and indices for the two auxiliary choices and the fixed fiber operations. The window bound \eqref{eq:widths} at that level is \(O_s(H-j+1)\). The residue transitions need \(O_s(s^j)\) entries at level \(j\), and the residue flag, \(L_a\) maps and inversion minor have \(O_s(b_H^2)\) entries in all. Summing \(\sum_{j=0}^H s^j(H-j+1)=O_s(d)\) gives the claimed linear storage. The explicit normalized functions and the dense systems that produce them are used during preprocessing.

\subsection{TVZ parameters}

By \eqref{eq:genus}, \(g_H/n\to1/(s-1)\). For \(s>2\) and \(0<R_0<1-1/(s-1)\), take \(\mu=\lfloor(R_0+1/(s-1))n\rfloor\). At all sufficiently large heights \(sd\le\mu<n\). The dimension from \eqref{eq:rr-decomp} is \(\mu+1-g_H\), and the designed distance is \(n-\mu\). Thus the rate tends to \(R_0\) and the designed relative distance to \(1-1/(s-1)-R_0\). This completes Theorem~\ref{thm:tower}.

\section{Comparison on a common alphabet}

The parameter comparison is particularly simple over \(\F_{19^4}\). Take \(u=19\) in Theorem~\ref{thm:walsh} and \(s=361\) in Theorem~\ref{thm:tower}. At designed relative distance tending to \(1/2\), the Walsh construction gives limiting rate \(31/70\) with \(O(n\log n)\) online cost and \(\softO(n)\) bit preprocessing. The original-tower construction gives limiting rate \(179/360\) and the complexity in Theorem~\ref{thm:tower}. The latter point also lies above the GV bound, since \(179/360>31/70\). Geometrically the Walsh construction has \(g_Y-1=h(g_X-1)\) and length \(hm\), so the outer cover preserves the normalized genus contribution \((g_X-1)/m\). The TVZ calculation uses all the standard good fibers of the original tower over the alphabet. The two theorems therefore give different combinations of rate, online cost and preprocessing cost on that alphabet.

\appendix
\section{Error-sensitive unique decoding for the Walsh construction}\label{sec:decoding}

Use the notation of Section~\ref{sec:walsh} and put \(W_j=\RR(jD_\infty)\) for \(j\ge0\), with \(W_j=0\) for \(j<0\). Let \(\tau=\lfloor(d^*-1)/2\rfloor\). The decoder has its own input-independent data, in addition to the encoding data of Theorem~\ref{thm:walsh}.

\begin{theorem}\label{thm:decode}
For the \(u=19\) construction in Theorem~\ref{thm:walsh} there is a Las Vegas unique decoder up to radius \(\tau\). After decoder preprocessing, its expected online cost for a received word with \(e\le\tau\) errors is \(\softO(n(e+1))\) operations in \(K\). The decoder takes the received word as its only online input.
\end{theorem}

\subsection{A low-rank locator calculation}

Choose a locator budget \(a\ge0\) with \(t+a<m\). Put \(F=W_a\), \(U=W_{t+a}\), \(a_0'=ha\), and \(B_0=\min\{a_0'-g_Y,d^*-a_0'-1\}\). Evaluation on \(W_{m+2g_X}\) is onto \(K^n\) by Riemann--Roch, since after subtracting \(D\) its degree is larger than \(2g_Y-2\). Extend a basis of \(U\) to an evaluation basis, separately in each character, and write \(V\) for its span. Then \(E_V=\ev_D|_V\) is an isomorphism. With nested bases let \(J_F\) be the inclusion of \(F\) into \(V\) in coordinates and let \(P_U\) discard the coordinates in \(U\). For a received word \(w\), form
\[
R_w=P_U E_V^{-1}\operatorname{diag}(w)E_VJ_F .
\]
The Walsh algorithm applies \(R_w\) and its transpose in \(O(n\log n)\) field operations. If \(w=\ev_D(f)+\eta\) with \(f\in W_t\), the contribution of \(f\) cancels because \(W_tF\subset U\). Consequently \(\rank R_w\le e=\wt(\eta)\).

For \(e\le B_0\), a kernel vector \(\lambda\) yields \(\nu\in U\) satisfying \(\ev_D(\nu)=w\ev_D(\lambda)\), where the product on the right is coordinatewise. The function \(\nu-\lambda f\) has at least \(n-e\) zeros and pole degree at most \(ht+a_0'<n-e\), so \(\nu=\lambda f\). If \(T\) is the error-point divisor, the kernel therefore equals \(\RR(aD_\infty-T)\). It is nonzero by Riemann--Roch, since \(a_0'-e\ge g_Y\).

\subsection{Kernel search and exact division}

Use a fixed extension \(K'/K\) of degree \(O(\log n)\) and size \(Q'\ge 64(n+g_Y+1)^4\), increasing the constant for the interpolation dimensions below if necessary. An irreducible polynomial can be found in the preprocessing by the Frobenius irreducibility criterion. All operator circuits extend by linearity, and field operations over \(K'\) give only polylogarithmic overhead over \(K\).

For an operator \(R\) of rank \(\rho\) with nonzero kernel, use independent invertible random diagonal matrices \(D_1,D_2\) and put \(A=D_2R^{\mathsf T}D_1R\). Up to sign, the coefficient of index \(\rho\) in the characteristic polynomial of \(A\) is
\[
\sum_{|I|=|J|=\rho}
 \det(R_{J,I})^2
 \prod_{j\in J}(D_1)_{jj}
 \prod_{i\in I}(D_2)_{ii}.
\]
The monomials for distinct pairs \((I,J)\) are distinct and at least one coefficient is nonzero. By the Schwartz--Zippel bound \cite{Schwartz}, the displayed value is nonzero except with probability at most \(2\rho/(Q'-1)\). On success, \(\rank A=\rho\), since \(\rank A\le\rank R\) and the nonzero coefficient is a sum of \(\rho\)-by-\(\rho\) principal minors. Then \(\ker A=\ker R\) by inclusion and dimension. All coefficients of higher index vanish by the rank bound, so zero has algebraic multiplicity \(\dim\ker R\). This equals its geometric multiplicity, and the minimal polynomial has the form \(Zg(Z)\) with \(g(0)\ne0\) and degree at most \(\rho+1\).

A random scalar Krylov sequence \(s_j=u^{\mathsf T}A^jv\), starting at \(j=0\), recovers the minimal polynomial by the Wiedemann recurrence method \cite{Wiedemann}. If the minimal polynomial of \(A\) has degree \(k\), then \(\det(s_{i+j})_{0\le i,j<k}\) is a polynomial in \(u,v\) of total degree \(2k\). To see that it is nonzero, take \(v\) cyclic on the companion block for the largest invariant factor and take \(u^{\mathsf T}\) to select the last coordinate in the basis \(v,Av,\ldots,A^{k-1}v\) on that block. The resulting Hankel matrix has zeros for \(i+j<k-1\) and ones for \(i+j=k-1\). When the determinant is nonzero, the scalar recurrence has degree \(k\), since it is annihilated by the matrix minimal polynomial and no recurrence of lower degree can give this Hankel matrix full rank. Thus the failure probability is at most \(2(\rho+1)/Q'\). For a fresh uniform vector \(z\), \(g(A)z\) is uniform on \(\ker R\) on success, since \(g(A)\) acts as an invertible scalar there and vanishes on the complementary image. A nonzero kernel vector is obtained with failure probability at most \(O((\rho+1)/Q')\) in total. Always verify the computed vector is nonzero and in the kernel of \(R\).

At budget \(b_0\), use the first \(2(b_0+1)\) sequence terms and \(O(b_0+1)\) applications of \(R,R^{\mathsf T}\). Use Berlekamp--Massey to compute the recurrence length \(\ell\) and connection polynomial \(C(T)=1+c_1T+\cdots+c_\ell T^\ell\), with
\[
 s_{j+\ell}+c_1s_{j+\ell-1}+\cdots+c_\ell s_j=0
\]
for all available terms starting at \(j=0\). Recover the monic polynomial as \(Z^\ell C(1/Z)\), using \(\ell\) even if \(\deg C<\ell\). For example, a sequence \((c,0,0,\ldots)\) with \(c\ne0\) has \(\ell=1\) and \(C(T)=1\), giving the polynomial \(Z\). If \(b_0\ge\rho\), then on a successful diagonal draw the sample contains at least \(2k\) terms, which determine the recurrence when the Hankel determinant is nonzero. Reject the attempt unless the recovered polynomial has \(Z\) as a simple factor. Use independent draws at budgets \(1,2,4,\ldots\), truncated at \(B_0\) in the combined decoder. When \(e\le B_0\), the first budget at least \(\rho\) costs \(\softO(n(e+1))\) including all preceding costs and the quadratic scalar recurrence computations. It fails with probability \(O(n/Q')\).

Prepare \(2a_0'+1\) distinct auxiliary completely split finite fibers of \(Y\to X\) over \(K'\), outside the code divisor. They exist by the Hasse--Weil bound and geometric connectedness. Every rational point of \(Y\) lies above a completely split fiber, because the group of the cover is defined over the constant field and the cover is unramified. The fibers can be found by enumeration. Store coefficient expansions through order \(t\) at a reference branch in each character for \(F,U,W_t\). Expansion on all branches then uses Walsh transforms. The expansion map on \(W_t\) is injective on each such fiber, since a kernel function would have at least \(h(t+1)>ht\) zeros with multiplicity. Store its character-wise left inverses.

At most \(a_0'\) auxiliary fibers contain a zero of a nonzero locator. Test the fibers in random order until finding one where \(\lambda\) is a unit at every branch. The expected number tested is less than two. Compute \(\nu/\lambda\) through order \(t\) there and reconstruct a candidate in \(W_t\) with the fixed inverses. Each tested fiber and the reconstruction take \(\softO(n)\) operations, since all precisions and character-block dimensions are \(O(\log n)\). For \(e\le B_0\) a successful locator gives the correct \(f\). For general inputs, equality \(\ev_D(\nu)=\ev_D(\lambda)\ev_D(f)\) certifies the function identity, because \(ht+a_0'<n\). Check that the candidate descends to \(K\) and has Hamming distance at most \(\tau\) from \(w\). These expansion and inversion tables use at most \(\softO(n^2)\) field elements with the working-field representation included.

\subsection{Decoding up to half the designed distance}

For a family with \(\delta=d^*/n\) bounded away from zero, the following fallback has expected cost \(\softO(n^2)\). Choose a constant multiplicity \(m_0\) and degree \(j_{\max}=m_0+\lfloor\delta m_0/4\rfloor\). Let \(L_0=\lfloor(m_0(n-\tau)-1)/h\rfloor\). Seek a nonzero
\[
P(Z)=\sum_{j=0}^{j_{\max}}P_jZ^j,\qquad P_j\in W_{L_0-jt},
\]
such that all coefficients of total degree less than \(m_0\) vanish in the local expansion after \(Z=w_i+Z'\) at the \(i\)-th received point. There are \(nm_0(m_0+1)/2\) homogeneous conditions. By Riemann--Roch the number of unknowns is at least
\[
(j_{\max}+1)\bigl(hL_0-g_Y+1-j_{\max}ht/2\bigr).
\]
To compare the two counts use \(\tau\le\delta n/2\), \(ht=(1-\delta)n\), \(hL_0\ge m_0(n-\tau)-h\), and \(g_Y=O(n)\). The coefficient of \(nm_0^2\) in the resulting lower bound for the excess, at \(j_{\max}=(1+\delta/4)m_0+O(1)\), is \(\delta^2(3+\delta)/32\). The other terms are \(O(nm_0)\) for the fixed family. Taking \(m_0\) sufficiently large gives a positive excess.

At each evaluation point use a local parameter \(v\) pulled back from \(X\). Fixed character matrices and the Walsh transform give the coefficients of \(P_j\) through order \(m_0-1\) in \(O(n\log n)\) operations. The constraint for bidegree \((a,b)\) is
\[
 \sum_{j\ge b}\binom jb w_i^{j-b}[v^a]P_j=0 .
\]
Each constraint uses a constant number of operations, and the transpose follows by reversing the linear circuit. A verified nonzero kernel vector is found by the same randomized method with budget \(O(n)\), repeating independently on failure. Expected cost is \(\softO(n^2)\). If \(f\in W_t\) agrees with \(w\) in at least \(n-\tau\) places, then \(P(f)\) has at least \(m_0(n-\tau)\) zeros with multiplicity and pole degree at most \(hL_0<m_0(n-\tau)\). Hence \(P(f)=0\).

For candidate recovery let \(J=\deg_Z P\). If \(J=0\), the nonzero polynomial has no roots, so the decoding ball is empty. Otherwise expand \(P\) at one evaluation point to precision \(\beta=hL_0+1\) using fixed dense tables. At least one coefficient survives by the pole bound. Let \(\nu_0\) be the least coefficient valuation and apply the power-series root algorithm of \cite{NRS} to \(v^{-\nu_0}P\) at precision \(\beta-\nu_0>0\). It gives at most \(j_{\max}\) classes \(b(v)+v^\alpha K'[[v]]\) with the coefficientwise congruence \(v^{-\nu_0}P(b(v)+v^\alpha Z)\equiv0\bmod v^{\beta-\nu_0}\). The coefficient of \(Z^J\) in \(P(b(v)+v^\alpha Z)\) is \(v^{J\alpha}P_J\). Since \(P_J\ne0\) has pole divisor bounded by \((L_0-Jt)D_\infty\), every returned class satisfies
\[
 \beta\le\ord_v(P_J)+J\alpha\le hL_0-Jht+J\alpha.
\]
Thus \(J\alpha\ge Jht+1\), so \(\alpha\ge ht+1\). The first \(ht+1\) coefficients uniquely determine an element of \(W_t\) by the zero bound. Read them from the class and use a precomputed left inverse of the single-point expansion. Certify candidates by descent, membership and distance at most \(\tau\). At most one passes because \(2\tau<d^*\). Dense tables take \(O(n^2)\) field operations to apply, and the root computation has soft-linear cost in the precision for constant degree, with polylogarithmic field overhead. If no candidate passes, the decoding ball is empty.

\subsection{Expected complexity of the combined decoder}

Choose \(a\) so \(ha\) is within \(O(h)\) of \((d^*+g_Y-1)/2\). If \(d^*/n-g_Y/n\) has a positive lower bound and \(h/n\to0\), then \(B_0=\Theta(n)\) and \(t+a<m\) for large \(n\). Run the bounded locator search and use the fallback if it gives no certified candidate. When \(e\le B_0\) the first adequate budget is at most \(2(e+1)\), and on its good event exact division succeeds. The chance of continuing past that stage is \(O(n/Q')\), so the expected contribution of the remaining stages and fallback is absorbed by \(\softO(n(e+1))\). When \(B_0<e\le\tau\) the \(\softO(n^2)\) bound is already \(\softO(ne)\). For \(u=19\) and the specified parameters, \(d^*/n\to1/2\), \(g_Y/n\to2/35\) and \(h/n\to0\). This proves Theorem~\ref{thm:decode}.


\begin{thebibliography}{99}

\bibitem{BRS} P. Beelen, J. Rosenkilde, and G. Solomatov.
Fast encoding of AG codes over \(C_{ab}\) curves.
\emph{IEEE Transactions on Information Theory} 67(3), 1641--1655, 2021.

\bibitem{Bruin} P. Bruin.
Computing in Jacobians of projective curves over finite fields.
\emph{Mathematics of Computation} 82(283), 1711--1756, 2013.

\bibitem{CK} D. G. Cantor and E. Kaltofen.
On fast multiplication of polynomials over arbitrary algebras.
\emph{Acta Informatica} 28(7), 693--701, 1991.

\bibitem{CG} J.-M. Couveignes and J. Gasnier.
Explicit Riemann--Roch spaces in the Hilbert class field.
\href{https://arxiv.org/abs/2309.06754}{arXiv:2309.06754}, revised 2024.

\bibitem{EH} K. Eisentr\"ager and S. Hallgren.
Computing the unit group, class group, and compact representations in function fields.
\emph{ANTS X}, Open Book Series 1, 335--361, 2013.

\bibitem{GS} A. Garcia and H. Stichtenoth.
On the asymptotic behaviour of some towers of function fields over finite fields.
\emph{Journal of Number Theory} 61(2), 248--273, 1996.

\bibitem{Gilbert} E. N. Gilbert.
A comparison of signalling alphabets.
\emph{Bell System Technical Journal} 31(3), 504--522, 1952.

\bibitem{Hess} F. Hess.
Computing Riemann--Roch spaces in algebraic function fields and related topics.
\emph{Journal of Symbolic Computation} 33(4), 425--445, 2002.

\bibitem{LW} A. G. B. Lauder and D. Wan.
Counting points on varieties over finite fields of small characteristic.
In \emph{Algorithmic Number Theory}, MSRI Publications 44, 579--612, 2008.

\bibitem{LiEtAl} S. Li, S. Liu, L. Ma, Y. Wan, and C. Xing.
Encoding of algebraic geometry codes with quasi-linear complexity \(O(N\log N)\).
\emph{IEEE Transactions on Information Theory} 71(7), 5013--5026, 2025.

\bibitem{MatsumotoEtAl} R. Matsumoto, J. Oishi, and O. Sakaniwa.
Fast encoding of algebraic geometry codes.
\emph{IEICE Transactions on Fundamentals} E84-A(10), 2514--2517, 2001.

\bibitem{NRS} V. Neiger, J. Rosenkilde, and E. Schost.
Fast computation of the roots of polynomials over the ring of power series.
\emph{Proceedings of ISSAC}, 349--356, 2017.
\href{https://arxiv.org/abs/1705.10658}{arXiv:1705.10658}.

\bibitem{NG} H. Niederreiter and R. G\"ottfert.
Factorization of polynomials over finite fields and characteristic sequences.
\emph{Journal of Symbolic Computation} 16(5), 401--412, 1993.

\bibitem{NW} A. K. Narayanan and M. Weidner.
Subquadratic time encodable codes beating the Gilbert--Varshamov bound.
\emph{IEEE Transactions on Information Theory} 65(10), 6010--6021, 2019.

\bibitem{Schwartz} J. T. Schwartz.
Fast probabilistic algorithms for verification of polynomial identities.
\emph{Journal of the ACM} 27(4), 701--717, 1980.

\bibitem{ShumEtAl} K. W. Shum, I. Aleshnikov, P. V. Kumar, H. Stichtenoth, and V. Deolalikar.
A low-complexity algorithm for the construction of algebraic-geometric codes better than the Gilbert--Varshamov bound.
\emph{IEEE Transactions on Information Theory} 47(6), 2225--2241, 2001.

\bibitem{Stichtenoth} H. Stichtenoth.
\emph{Algebraic Function Fields and Codes}, second edition.
Springer, 2009.

\bibitem{TVZ} M. A. Tsfasman, S. G. Vl\u{a}du\c{t}, and Th. Zink.
Modular curves, Shimura curves, and Goppa codes, better than Varshamov--Gilbert bound.
\emph{Mathematische Nachrichten} 109, 21--28, 1982.

\bibitem{Varshamov} R. R. Varshamov.
Estimate of the number of signals in error correcting codes.
\emph{Doklady Akademii Nauk SSSR} 117, 739--741, 1957.

\bibitem{Wiedemann} D. H. Wiedemann.
Solving sparse linear equations over finite fields.
\emph{IEEE Transactions on Information Theory} 32(1), 54--62, 1986.

\end{thebibliography}
\end{document}